# Estimating anemia trajectories in school-age children in low- and middle-income countries. A modeling study using data from under-five children and women

**Tom Forzy**[1,2]

[1]Epidemiology, Biostatistics and Prevention Institute, Department of Epidemiology, University of Zurich, Zurich, Switzerland

[2]Department of Global Health and Population, Harvard T.H. Chan School of Public Health, Boston, MA, USA

**Corresponding author**

Tom Forzy
Epidemiology, Biostatistics and Prevention Institute, University of Zurich, Switzerland
Department of Global Health and Population, Harvard T.H. Chan School of Public Health, Boston, MA, USA
E-mail tom.forzy@uzh.ch

# Abstract

**Background.** Anemia monitoring focuses on children under five and on women of reproductive age. Yet, WHO does not provide any estimate for school-age children (5 to 14 years), even though it recommends iron supplementation for this group where anemia is frequent. In this study, we developed and validated models that estimate anemia in school-age children from the much larger amount of hemoglobin data collected in under-five children and women.

**Methods.** We harmonized individual hemoglobin data from 195 surveys in 58 countries (about 4.6 million individuals). These included 177 Demographic and Health Surveys (DHS) and Malaria Indicator Surveys, and surveys testing all ages in the United States, Mexico, Malawi and China. We fitted generalized additive models of hemoglobin by age and sex, with survey-specific deviations, to interpolate the 5 to 14 age range. We validated this approach by hiding school-age children in 14 surveys that tested them, including Kenya, Egypt, Malawi and China. We estimated an age-specific correction for capillary sampling from paired capillary and venous surveys in Malawi. Lastly, a Bayesian hierarchical model linking school-age anemia to WHO estimates provided trajectories for 192 countries from 2000 to 2019.

**Results.** In Mexico, within-survey interpolation predicted school-age anemia with a mean absolute error of 1.7 percentage points. In venous surveys, predicted and observed prevalence were 25.1% and 24.6% in Malawi, and 8.1% and 6.6% in China. In capillary surveys from Kenya and Egypt, the error was 7.9 points, and fell to 4.6 points after correcting for capillary sampling. Capillary hemoglobin was about 1 g/dL lower than venous hemoglobin in children under five, but only 0.3 to 0.5 g/dL lower in women. Across 177 DHS surveys, interpolated school-age anemia had a median of 23% after correction. We estimated that 17.2% (95% uncertainty interval 13.4 to 22.7) of school-age children were anemic globally in 2019, or 227 million (177 to 299) children.

**Conclusions.** Anemia in school-age children can be estimated from the hemoglobin data already collected in under-five children and adults. However, capillary sampling seems to inflate anemia in DHS surveys, and most strongly in young children. This bias should be corrected before such estimates are used to guide iron supplementation policies.

# 1. Introduction

Since the early 2000s, large progress has been made in reducing anemia in children under five and in women in low- and middle-income countries (LMICs). This progress has been tracked through the Demographic and Health Surveys (DHS) and national micronutrient surveys, which made hemoglobin testing a routine part of population health monitoring[1]. As a result, WHO now publishes national anemia estimates for these two groups[2], and the World Health Assembly has set a target for anemia in women [3].

However, school-age children are still largely outside of these efforts. Yet, anemia in this age group is known to affect cognition, school performance and physical capacity[4]. WHO recommends intermittent iron supplementation for school-age children where anemia prevalence reaches 20% or more [5]. Still, WHO does not publish anemia estimates for children aged 5 to 14 years, and only very few countries have a recent national estimate[6].

The Global Burden of Disease (GBD) study is today the only source of national anemia estimates for this age group[7] . However, its estimates for young children and women are higher than survey values[8], and the data behind its school-age estimates have not been described. In a companion paper, we could identify 140 surveys from 58 countries that measured hemoglobin in school-age children[6]. Most of these surveys also tested under-five children or women, and school-age anemia was found to follow closely the levels in these groups.

This points to a real opportunity for estimation. DHS surveys test children aged 6 to 59 months and adults aged 15 to 49 years in the same households, across more than 60 countries [1]. School-age children therefore are right between two groups that are routinely measured. This is why, in this paper, we develop models that estimate anemia in school-age children from data in under-five children and women. We first validate a within-survey interpolation approach using surveys that tested all ages. We then apply it to DHS surveys, and develop a Bayesian model to predict anemia in countries without data. Lastly, we provide national, regional and global trajectories of anemia in school-age children from 2000 to 2019.

# 2. Methods

We first harmonized individual hemoglobin data from surveys testing all ages and from DHS surveys. We then developed two complementary models, one interpolating hemoglobin within surveys and one predicting school-age anemia across countries. We provide a description of the data sources and models below.

## 2.1. Data sources

### 2.1.1. Surveys testing all ages

We used four sources that measured hemoglobin across all ages in the same households. The first was the US National Health and Nutrition Examination Survey (NHANES), with 11 cycles from 1999 to 2023 (65,530 individuals aged 6 months to 49 years)[9]. The second was the Mexican National Health and Nutrition Survey (ENSANUT), with rounds in 2006, 2012, 2018-19 and 2024 (129,728 individuals)[10]. The third was the Malawi Micronutrient Survey 2015-16 (2,962 individuals, including 787 children aged 5 to 14 years)[11]. It measured hemoglobin in venous blood, within the clusters of the 2015-16 Malawi DHS. The fourth was the 2009 biomarker wave of the China Health and Nutrition Survey (CHNS), with venous hemoglobin in 9,478 individuals from 9 provinces, aged 7 years and older, including 675 children aged 5 to 14 years[12].

We also used the baseline survey of the Health and Literacy Intervention (HALI) trial in coastal Kenya in 2010. It measured capillary hemoglobin with HemoCue in 4,824 pupils aged 5 to 18 years from 101 primary schools[13]. It has no under-five children or adults. For this reason, we used it only to inform the age curve within school ages, and not for validation.

### 2.1.2. Demographic and Health Surveys

DHS are nationally representative household surveys conducted approximately every five years. We harmonized the household member files of all DHS, Malaria Indicator Surveys and AIDS Indicator Surveys with hemoglobin. This gave 177 surveys from 55 countries (4.35 million individuals). Most surveys measured hemoglobin in children aged 6 to 59 months and in women aged 15 to 49 years. Men were tested in 45 surveys. Five surveys also tested school-age children. These were the Kenya Malaria Indicator Surveys of 2015 and 2020, which tested all children aged 6 months to 14 years. They also included the Egypt DHS of 2000, 2005 and 2014, which tested never-married youth. Hemoglobin was measured in capillary blood with HemoCue devices[1].

### 2.1.3. Aggregated estimates and covariates

For the cross-country model, we used the school-age anemia estimates extracted in our companion inventory[6] (129 estimates from 44 surveys in 28 countries). We matched them to WHO modeled anemia prevalence for the same country and year [2]. We used estimates in children aged 6 to 59 months and in non-pregnant women aged 15 to 49 years. We also derived anemia in adolescent girls aged 15 to 19 years from WHO estimates in women. For this, we used the ratio between these groups in each country's DHS surveys. Lastly, we extracted country covariates from the World Bank, including malaria incidence, gross domestic product per capita, access to basic sanitation, and under-five mortality [14].

## 2.2. Harmonization

We harmonized all individual data into a common format, including age, sex, pregnancy status, hemoglobin, survey weights, strata, clusters and altitude. We adjusted hemoglobin for altitude using the CDC formula, as used by the DHS [15,16]. We then defined anemia using the 2001 WHO cut-offs [17]. These are 11.0 g/dL for children aged 6 to 59 months, 11.5 g/dL at 5 to 11 years, and 12.0 g/dL at 12 to 14 years. Pregnant women were excluded. As a quality check, our harmonized ENSANUT data could reproduce the published school-age anemia prevalence in 2012 (10.2% compared with 10.1%) and 2018-19 (20.9% compared with 21.2%) [18].

Capillary and venous samples often give different hemoglobin values, and surveys using capillary blood, such as the DHS, tend to report lower hemoglobin than venous surveys [19,20]. We quantified this bias in Malawi, where the 2015-16 micronutrient survey measured venous hemoglobin in the same clusters and year as the DHS. We compared altitude-adjusted mean hemoglobin by age group and sex in the clusters covered by both surveys. Based on this comparison, we defined an age-specific correction of 1.0 g/dL below age 5, decreasing linearly to 0.4 g/dL at age 15, and constant thereafter. We applied it to all capillary DHS data in our main analysis, and report uncorrected results as a sensitivity analysis.

## 2.3. Within-survey interpolation model

We modeled hemoglobin as a smooth function of age, separately by sex, using generalized additive models [21]. The model combined an age curve shared by all surveys with a smooth survey-specific deviation. In a survey without school-age data, the shared curve informs the shape of hemoglobin between ages 5 and 14. The survey's own under-five and adult data then fix its level at both ends (i.e., below age 5 and above age 15). We converted predicted hemoglobin into anemia prevalence using the empirical distribution of residuals in school-age children.

We validated this approach in 14 surveys that tested school-age children as well as younger children or adults. These were three NHANES cycles, four ENSANUT rounds, the Malawi and China venous surveys, and five capillary surveys from Kenya and Egypt. For each survey, we hid all children aged 5 to 14 years, refitted the model, and predicted their hemoglobin and anemia prevalence. We compared predictions made with the age curve learned from all other surveys and from other countries only. For the venous surveys, we report validation from the model fitted to uncorrected DHS data. Lastly, we applied the model to all DHS surveys, with uncertainty derived from 100 simulations of model coefficients.

One issue is that very large surveys can dominate such a model. We therefore kept every individual, but weighted each DHS survey so that it counted like 3,000 individuals. This prevents the largest surveys (e.g., India) from bending their own age curve too freely across the hidden age range.

Similarly, each survey contributed at most 200 residuals per year of age and sex to the residual distribution used to compute prevalence. In a sensitivity analysis, we instead fitted the model to random samples of 3,000 individuals per DHS survey.

### 2.4. Cross-country Bayesian model

To predict anemia in countries without data, we fitted a Bayesian hierarchical model on the logit scale. School-age anemia was modeled as a function of WHO modeled anemia in under-five children and women. We adjusted for the age band of each estimate and for the share of the band above age 12, where the cut-off changes. We also included indicators for non-WHO cut-offs and school-based sampling, with random effects for countries and surveys. We compared four sets of predictors, including adolescent girls and country covariates, using leave-one-country-out cross-validation. The model was fitted with rstanarm (four chains of 3,000 iterations) [22]. Predictions for new countries included uncertainty in the country and survey effects.

### 2.5. National, regional and global estimates

We applied the Bayesian model to WHO anemia estimates for 192 countries from 2000 to 2019. We derived uncertainty intervals from 1,000 posterior draws. In each draw, every country received one country effect, kept constant across years. Countries with survey data used their own estimated effect, while other countries received a new draw from the estimated distribution of country effects. Survey-level and residual variation were excluded, as they reflect measurement rather than true population prevalence. We also propagated the uncertainty of the WHO input estimates. In each draw, we sampled under-five and women's anemia on the logit scale from their published 95% uncertainty intervals. Input errors were correlated over time within countries (correlation 0.9), and between under-five children and women (correlation 0.5). In sensitivity analyses, we varied the correlation over time from 0 to 1, and removed input uncertainty altogether. We weighted national estimates by the population aged 5 to 14 years from the World Bank [23] to obtain regional and global estimates within each draw. We report medians and 95% uncertainty intervals (UI). For each country, we also computed the probability that anemia exceeded the WHO threshold of 20%, as the share of draws above this threshold. We classified countries using the WHO public health categories (below 5%, 5 to 19.9%, 20 to 39.9%, and 40% or more) [24]. All analyses were performed in R [25].

## 3. Results

### 3.1. Within-survey interpolation

Within-survey interpolation reproduced hemoglobin in hidden school-age children with good accuracy (Fig. 1). In Mexico, the mean absolute error was 1.7 percentage points, with almost no bias (minus 0.1 points), and the error in mean hemoglobin was 0.09 g/dL. In the two venous surveys, predicted and observed school-age anemia were 25.1% and 24.6% in Malawi, and 8.1% and 6.6% in China. In China, the error in mean hemoglobin was only 0.03 g/dL, even though the survey had no children under seven. In the United States, anemia was overestimated by 4.1 points, as small errors in mean hemoglobin weigh a lot when prevalence is below 7%.

In the capillary surveys from Kenya and Egypt, the model overestimated school-age anemia by 6.6 points on average (mean absolute error 7.9 points). After correcting for capillary sampling, the mean absolute error fell to 4.6 points. The largest error was in Egypt in 2005 (plus 10.8 points after correction), where only never-married adolescents aged 10 to 14 years were tested. Learning the age curve from other countries only increased the error in Mexico from 1.7 to 4.1 points. This suggests that the shape of hemoglobin across ages transfers only partly from one setting to another. When the model was fitted to random samples of 3,000 individuals per DHS survey, the corrected error in Kenya and Egypt ranged from 3.8 to 5.0 points, depending on the sample.

## 3.2. Capillary versus venous hemoglobin

In Malawi, venous hemoglobin was higher than capillary hemoglobin in all age groups (Fig. 2). The difference was 0.9 to 1.1 g/dL in children under five, but only 0.3 to 0.5 g/dL in women aged 15 to 49 years. This age pattern explains why a uniform correction, as used in an earlier version, overcorrected school-age anemia. It also implies that capillary sampling inflates anemia the most in young children.

These differences have strong consequences on prevalence. In the Malawi clusters, under-five anemia was 63% in the DHS and 30% in the micronutrient survey. Across all DHS surveys, the correction lowered median under-five anemia from 60% to 33%.

## 3.3. Interpolation in all DHS surveys

We then applied the model to 177 DHS surveys from 55 countries. After correcting for capillary sampling, interpolated school-age anemia had a median of 23% (IQR 12 to 35). It represented a median of 0.70 times under-five anemia in the same survey. In the latest survey of each country, school-age anemia exceeded the WHO threshold of 20% in 28 of 55 countries, and 40% in eight. Without correction, the median was 45% and 45 countries exceeded 20%.

Corrected estimates were close to independent venous surveys in Malawi and India, but not in Jordan. In Malawi, interpolated school-age anemia was 19.2%, compared with 24.6% in the micronutrient survey. In India, it was 26.2% in the 2015-16 DHS, compared with 23.5% at ages 5 to 9 and 24.1% at ages 10 to 14 in the Comprehensive National Nutrition Survey [26]. In Jordan, it was 19.3%, compared with 6.0% in children aged 6 to 12 years in the 2019 national micronutrient survey[27]. In coastal Kenya, school-age anemia measured in the HALI school survey in 2010 (45.0%) was very close to that measured in the Coast region by the 2020 Malaria Indicator Survey (46.9%). Additionally, uncorrected estimates were very close to GBD values (mean difference 0.7 points across 57 surveys) [7], while corrected estimates were 19.5 points lower. One interpretation could be that GBD estimates inherit the bias of capillary sampling.

### 3.4. Cross-country model and validation

In the cross-country model, under-five anemia was the main predictor of school-age anemia (posterior mean coefficient 0.81 on the logit scale, 90% credible interval 0.39 to 1.23). Anemia in women and adolescent girls did not add predictive value once under-five anemia was included. Country covariates also did not improve predictions, and slightly increased errors. We then assessed the model by leave-one-country-out validation. For surveys using the WHO cut-offs, the mean absolute error was 7.0 percentage points (bias of minus 1.4 points). On the 17 survey estimates also covered by GBD, the mean absolute error was 6.1 points for our model (non-Bayesian version) and 14.1 points for GBD. The 95% prediction intervals included 91% of observed values.

### 3.5. Global, regional and national trajectories

We estimated that 17.2% (95% UI 13.4 to 22.7) of school-age children were anemic globally in 2019, down from 21.2% (16.0 to 28.4) in 2000 (Fig. 3 and Fig. 4). This corresponds to 227 million (177 to 299) anemic school-age children in 2019, compared with 259 million (196 to 346) in 2000. Prevalence was highest in Africa (27.6%, 19.7 to 38.4) and South-East Asia (20.8%, 12.1 to 35.6). It was lowest in the Americas (7.4%, 5.2 to 10.4) and Europe (8.2%, 5.4 to 12.1).

Prevalence declined in all regions. However, in Africa, population growth outpaced this decline. The number of anemic school-age children increased from 66 million (45 to 91) in 2000 to 81 million (58 to 113) in 2019. This increase was found in more than 99% of draws. In 2019, 43 countries had a central estimate above the WHO threshold of 20% for iron supplementation, and two were above 40%. Most of these countries were in sub-Saharan Africa and South Asia, and most had no national survey of anemia in school-age children. However, national intervals remained wide. No country had its whole interval above 20%, while 141 countries could not be excluded from this category. Overall, 12 countries had a probability of 90% or more of exceeding the threshold, and 31 a probability between 50% and 89% (Fig. 3B). These countries were concentrated in West and Central Africa, the Horn of Africa, South Asia and Yemen. Propagating the uncertainty of WHO inputs widened national intervals, but barely changed regional and global intervals. Results were also robust to the assumed correlation of input errors over time (global prevalence in 2019 between 17.2% and 17.3%).

## 4. Discussion

This paper presents a first set of models and estimates for anemia in school-age children in LMICs. Within surveys, hemoglobin in school-age children could be interpolated from under-five children and adults, with errors of about 1 to 2 points in venous surveys, except in the United States. Across countries, under-five anemia emerged as the key predictor of school-age anemia. This suggests that the large body of existing under-five data can be used to monitor a much broader age range.

Our results also suggest a large and growing burden. More than 200 million school-age children were anemic in 2019, and their number increased in Africa despite declining prevalence. In particular, 43 countries likely exceeded the WHO threshold for intermittent iron supplementation, but most of them have no national data for this age group. The width of national intervals also shows that national surveys remain essential to confirm which countries should implement supplementation. Such estimates could help target school health programs (e.g., school feeding and iron supplementation) where they are most needed.

Furthermore, our results raise an important methodological issue. DHS surveys measure hemoglobin in capillary blood, which yields lower values than venous blood. In Malawi, this difference was about 1 g/dL in young children, but less than 0.5 g/dL in women. As a result, capillary sampling roughly doubled under-five anemia compared with venous sampling. Interpolated school-age anemia on the uncorrected DHS scale was also much higher than in venous surveys. After an age-specific correction, it was close to independent venous estimates in Malawi and India, but remained much higher in Jordan. GBD estimates closely matched uncorrected DHS values, which may explain why GBD is consistently higher than venous surveys. Harmonizing blood sampling methods should therefore be a priority before using DHS-based estimates for policy.

Indeed, our cross-country model performed better than GBD on the surveys covered by both. GBD estimates were on average 13 points higher than survey values, consistent with earlier comparisons for young children and women [6,8]. In summary, these results emphasize the value of anchoring school-age estimates to survey data, and of using transparent models whose inputs can be looked at in details.

However, our approach presents a few important limitations. First, and most importantly, our capillary correction relies on a single paired survey in Malawi. Its magnitude may vary with devices, sampling protocols and settings, and should be confirmed with other paired surveys, such as India NFHS and CNNS [28]. Second, only five capillary surveys from two countries provided school-age data for validation, and errors remained larger there than in Mexico, Malawi and China. Egypt was the main source of error, as its surveys tested only never-married adolescents. Third, results depended on how much weight the largest surveys received. A model fitted to random samples of each survey gave errors that varied with the sample. Fourth, CHNS and the HALI survey are not nationally representative and have no sampling weights. Fifth, the cross-country model was trained on only 28 countries, and does not yet use the DHS-based school-age estimates. Its prediction intervals were also slightly too narrow, and we approximated the uncertainty of WHO inputs from their published intervals. Sixth, our WHO input series ended in 2019, and our GBD comparison covered 2018 to 2020 only. Lastly, we used the 2001 WHO cut-offs and the CDC altitude formula, while the 2024 WHO guideline introduced new thresholds and adjustments [29]. Future versions will add partner microdata, validate the capillary correction in more paired surveys, apply the 2024 WHO guideline and extend the series beyond 2019.

## 5. Conclusions

This study shows that under-five and adult data can be used to estimate anemia in school-age children. By combining survey microdata, a transparent age-curve model and a Bayesian cross-country model, we propose a first quantitative framework to monitor this neglected but very important age group. The approach can easily be extended as more surveys and harmonized microdata become available. We therefore invite researchers and institutions holding relevant data to join this effort.

## Declarations

**Ethics.** Ethical approval was not required for this secondary analysis of anonymized data.

**Funding.** None.

**Competing interests.** None.

**Data and code availability.** Analysis code is available from the corresponding author on request, and will be made public in a later version of this preprint. Microdata are available from their original providers (NHANES, INSP, the DHS Program, the Carolina Population Center for CHNS, and the World Bank Microdata Library for HALI).

**Author contributions.** TF designed the study, harmonized the data, developed the models and wrote the manuscript.

**Use of AI tools.** The author used Claude (Anthropic) to assist with data processing, and language translation and editing. The author reviewed and edited all content and takes full responsibility for it.

# Figures

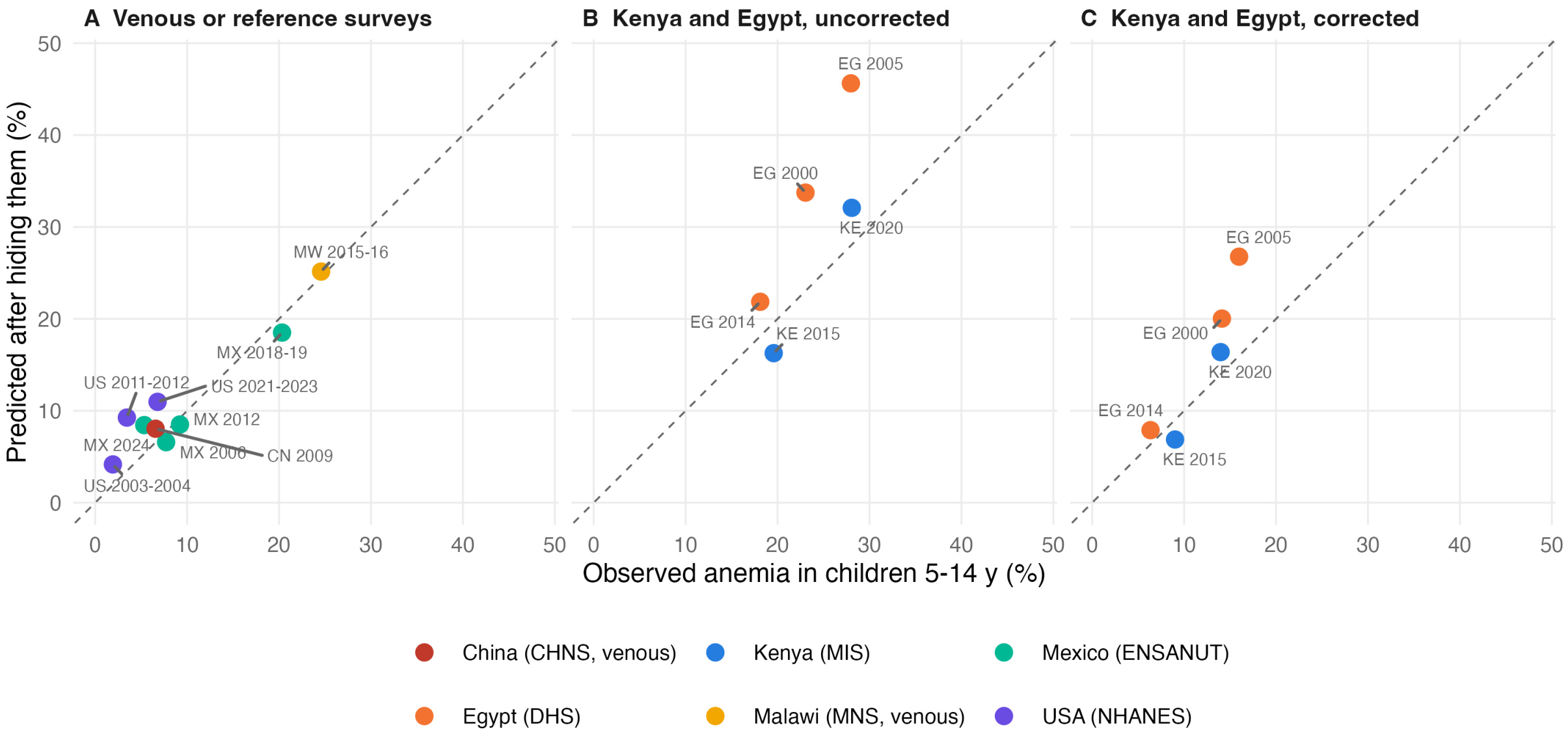

Fig. 1. Validation of within-survey interpolation. School-age children were hidden and predicted from the other ages in the same survey. (A) Surveys with venous or reference-quality hemoglobin (United States, Mexico, Malawi, China). (B) Capillary surveys from Kenya and Egypt, uncorrected. (C) The same surveys after correcting for capillary sampling.

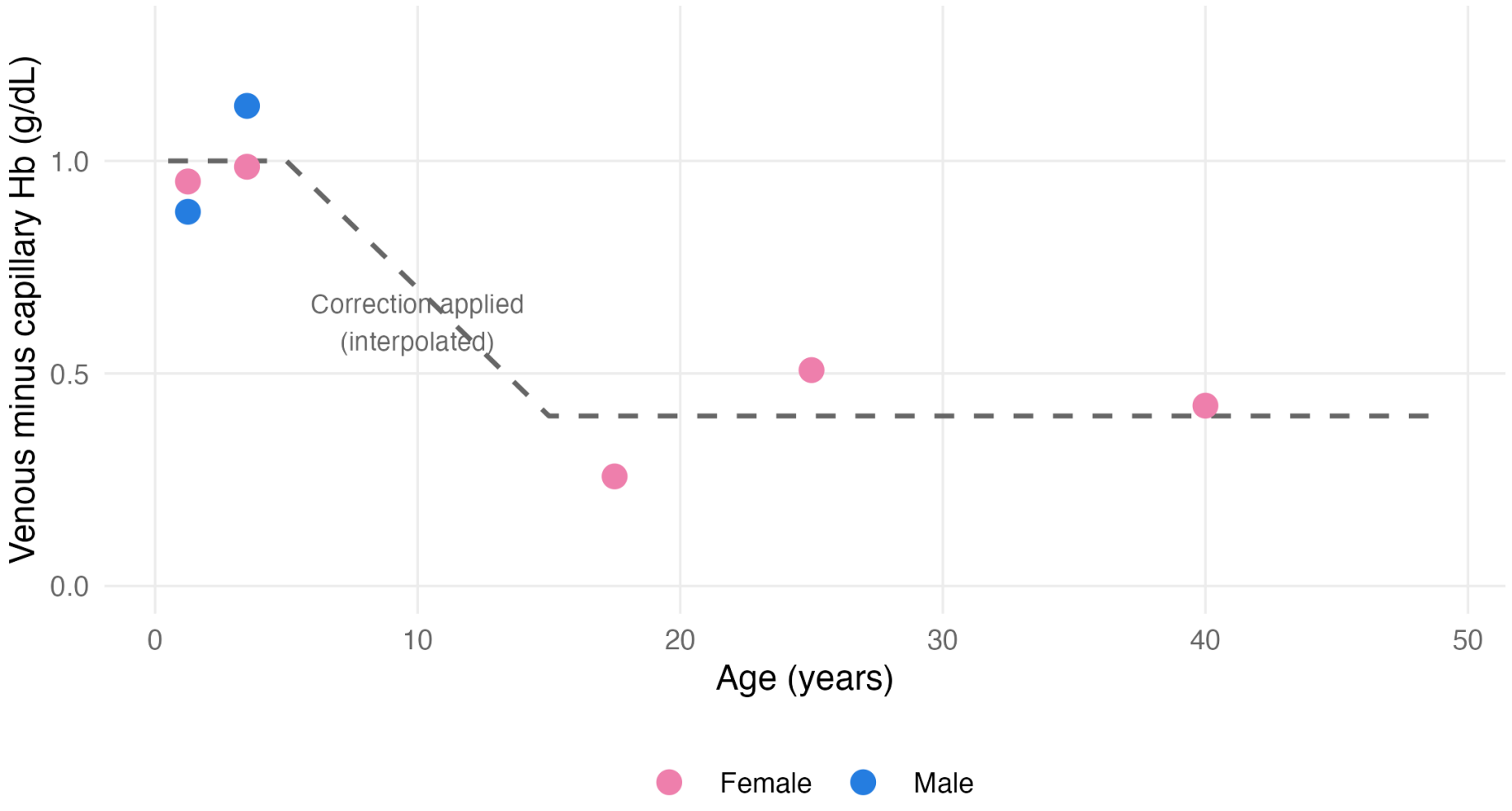

Fig. 2. Difference between venous and capillary hemoglobin by age and sex, from Malawi 2015-16 in clusters covered by both the micronutrient survey and the DHS. The dashed line shows the age-specific correction applied to DHS data.

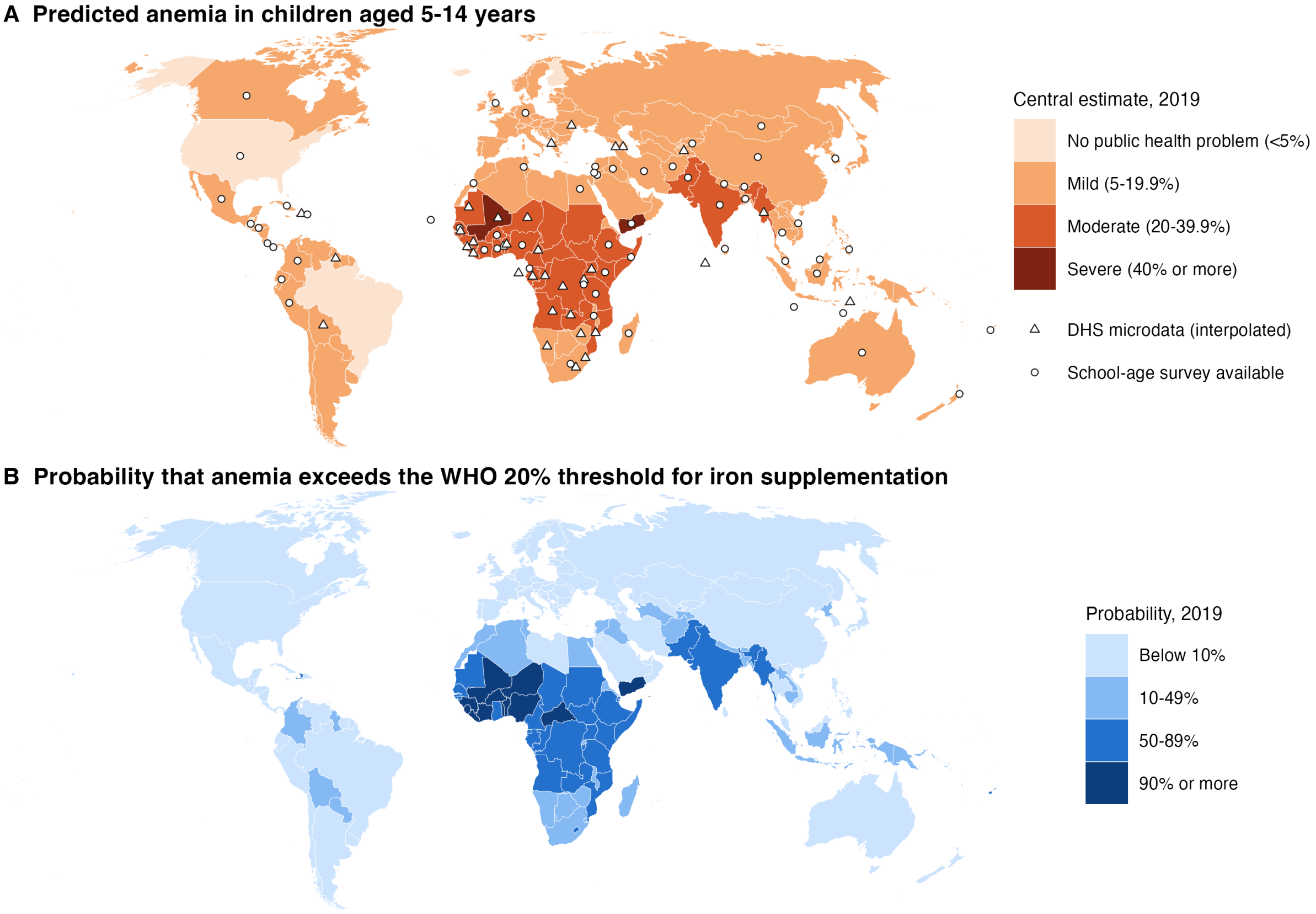

Fig. 3. Anemia in children aged 5 to 14 years in 2019. (A) Main estimate, disaggregated by WHO public health category. Circles show countries with a national survey of school-age anemia, and triangles show countries with DHS microdata used for interpolation. (B) Probability that anemia exceeds the WHO threshold of 20% for intermittent iron supplementation, from 1,000 posterior draws.

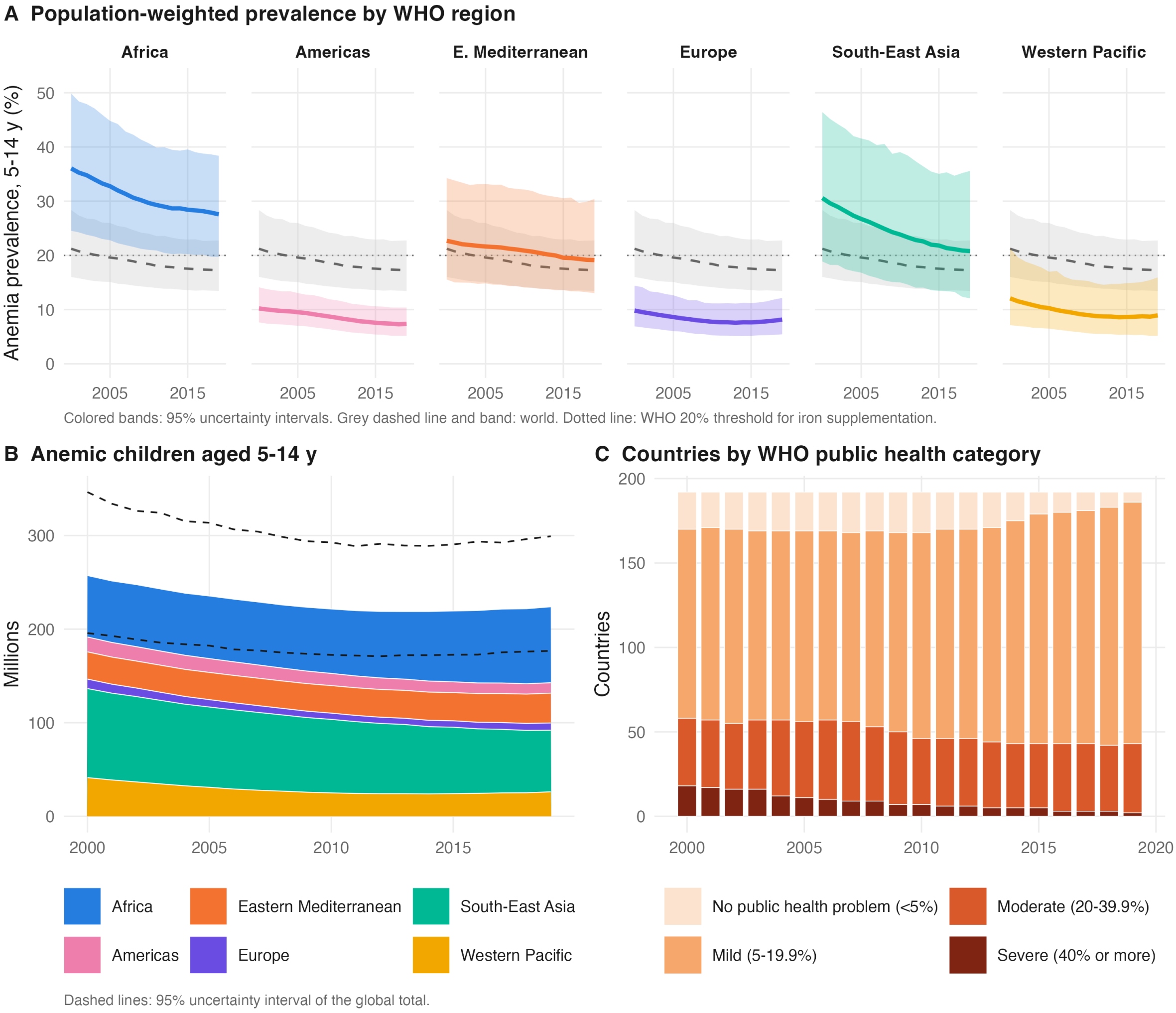

Fig. 4. Trajectories of anemia in school-age children, 2000 to 2019. (A) Population-weighted prevalence by WHO region, with 95% uncertainty intervals. The grey dashed line and band show the world estimate. (B) Number of anemic children aged 5 to 14 years, with the 95% uncertainty interval of the global total. (C) Number of countries in each WHO public health category, based on central estimates.